\documentclass[conference,letterpaper,10pt]{IEEEtran}
\usepackage[T1]{fontenc}
\usepackage{amsmath,amssymb,graphicx,booktabs}
\usepackage{newtxtext,newtxmath}
\usepackage[scaled=0.94]{inconsolata}
\usepackage{microtype,cite,balance,xcolor}
\definecolor{link}{HTML}{145C74}
\definecolor{accent}{HTML}{006A63}
\newcommand{\PaperAuthor}{Riling Li, Xiaoming Sun}
\usepackage[colorlinks=true,linkcolor=link,citecolor=accent,urlcolor=link,
  pdfauthor={\PaperAuthor},
  pdftitle={SOFT v3: Fast and Exact Simulation of Fault-Tolerant Quantum Circuits under Coherent Noise}]{hyperref}
\graphicspath{{figures/}}
\newcommand{\GF}{\mathbb F_2}
\newcommand{\I}{\mathrm{i}}
\newcommand{\e}{\mathrm{e}}
\newcommand{\ket}[1]{\lvert #1\rangle}

\newcommand{\bra}[1]{\langle #1\rvert}
\newcommand{\sci}[2]{#1\!\times\!10^{#2}}

\newcommand{\toptab}{\centering\footnotesize\renewcommand{\arraystretch}{1.09}}
\DeclareMathOperator{\rank}{rank}

\title{SOFT v3: Fast and Exact Simulation of\\Fault-Tolerant Quantum Circuits\\under Coherent Noise}
\author{\IEEEauthorblockN{Riling Li\textsuperscript{*}, Xiaoming Sun\textsuperscript{*}}
\IEEEauthorblockA{Institute of Computing Technology, Chinese Academy of Sciences}
\IEEEauthorblockA{\small\textsuperscript{*}Corresponding authors\quad
  \texttt{\href{mailto:haoliri0@gmail.com}{haoliri0@gmail.com},
  \{\href{mailto:liriling@ict.ac.cn}{liriling},
  \href{mailto:sunxiaoming@ict.ac.cn}{sunxiaoming}\}@ict.ac.cn}}}

\newcommand{\bench}[1]{\csname bench#1\endcsname}
\begin{document}
\maketitle
\begin{abstract}
Coherent noise complicates the classical simulation of fault-tolerant
quantum circuits. In our model, residual $ZZ$ interactions during
CNOT gates add 2,150 non-Clifford rotations to the 42-qubit circuit
for magic state cultivation at distance $d=5$.
We present SOFT v3, an exact simulator for circuits that compile
to commuting $X$-type rotations with deferrable measurements.
We combine the generalized stabilizer tableau with tensor network
contraction to reduce the readout space and reuse conditional
states. We benchmark magic state cultivation and surface-code
memory at $d=3$ and $5$ on CPUs and a GPU.
Our speedups measure steady-state throughput for long runs
that amortize precomputation. With stochastic Pauli noise at
$p=0.1\%$ and $\exp(0.02\I ZZ)$ rotations, SOFT v3 returns
complete cultivation records $\bench{WideThree}\times$ and
$\bench{WideFive}\times$ as fast as the fastest competing
simulator tested on 64 CPU cores at $d=3$ and $5$, respectively.
On one core the corresponding speedups are
$\bench{CoreThree}\times$ and $\bench{CoreFive}\times$ for
cultivation and $\bench{MemThree}\times$ and
$\bench{MemFive}\times$ for memory.
For $d=5$ cultivation at $p=0.1\%$, replacing
$\exp(0.01\I ZZ)$ with $\exp(0.02\I ZZ)$ raises the discard rate
from $93.55\%$ to $99.16\%$. The logical error rate after
postselection rises by about two orders of magnitude, from
$\sci{3.97}{-7}$ to $\sci{3.59}{-5}$.
\end{abstract}


\section{Introduction}\label{sec:intro}
The Gottesman--Knill theorem establishes that stabilizer circuits
can be efficiently simulated on classical computers~\cite{gottesman,aaronson}.
This property extends naturally to circuits subject to stochastic
Pauli noise and forms the foundation of high-performance stabilizer
simulators such as Stim~\cite{stim}. Universal fault-tolerant quantum
computation, however, requires non-Clifford resources, which can
substantially increase the cost of classical
simulation~\cite{bravyikitaev,bravyigosset}. A prominent example is
magic state cultivation (MSC), a protocol introduced by Gidney
et~al.\ in 2024 for preparing high-fidelity logical $T$
states~\cite{cultivation}. Owing to the computational difficulty
of directly simulating the distance-five ($d=5$) cultivation circuit,
the original study relied on Clifford proxies to estimate the
performance of $T$-state cultivation~\cite{cultivation,wanexact}.\looseness=-1

In late 2025, we used SOFT~\cite{soft} to perform what was,
to our knowledge, the first large-scale ground-truth simulation
of the \emph{ungrown} $d=5$ MSC circuit, which comprises the
injection and cultivation stages and excludes the subsequent
escape stage. We collected over 200 billion samples using
16 NVIDIA H800 GPUs within 20 days.
These simulations revealed that, at physical error probabilities
$p=10^{-3}$ and $5\times10^{-4}$, the logical error rates after
postselection were nearly an order of magnitude higher than the
corresponding estimates derived from Clifford proxies~\cite[Table~I]{soft}.
In July 2026, we introduced SymFT~\cite{symft}, the second generation
of SOFT, which improved GPU sampling throughput over its predecessor
by more than two orders of magnitude on the tested MSC circuits.
Several other simulators, including Tsim~\cite{tsim,tsimactive},
Clifft~\cite{clifft}, and Magna~\cite{magna}, have also demonstrated
efficient simulation of $d=5$ MSC circuits.\looseness=-1

Despite these advances, most large-scale simulations of magic state
cultivation have focused on stochastic Pauli
noise~\cite{cultivation,wanexact,soft,symft,clifft,magna}. Coherent
noise introduces an additional computational challenge. Even small
coherent overrotations can introduce non-Clifford operations throughout
a circuit~\cite{harper,camps}, potentially far outnumbering the
non-Clifford gates required by the protocol itself
(Table~\ref{tab:plans}). Furthermore, interference between different
error paths can substantially affect both the
postselection acceptance probability and the conditional logical
error rate (LER)~\cite{bravyi,beale,iverson}.

In this work, we present SOFT v3\footnote{The project remains available at
\href{https://github.com/haoliri0/SOFT}{\texttt{github.com/haoliri0/SOFT}}.},
an exact simulator for fault-tolerant circuits that compile to
commuting Pauli rotations with deferrable measurements in the
form described in Sec.~\ref{sec:reduce}. We contract a tensor
network tailored to the readout without applying the Pauli
twirling approximation (PTA)~\cite{camps} or truncating the bond
dimension. We target long runs that amortize circuit preparation. On 64 CPU cores with $0.1\%$
stochastic Pauli noise, SOFT v3 accumulates MSC counts
$\bench{SymThree}\times$ and $\bench{SymFive}\times$ as fast
as SymFT at $d=3$ and $5$, respectively. After adding
$\exp(0.02\I ZZ)$ rotations, the steady-state speedups for
complete records are $\bench{WideThree}\times$ and
$\bench{WideFive}\times$ over the faster of Clifft and Tsim
(Table~\ref{tab:coherent}).

\section{Adding Coherent Noise}\label{sec:noise}

\begin{figure*}[t]
\centering
\includegraphics[width=\textwidth]{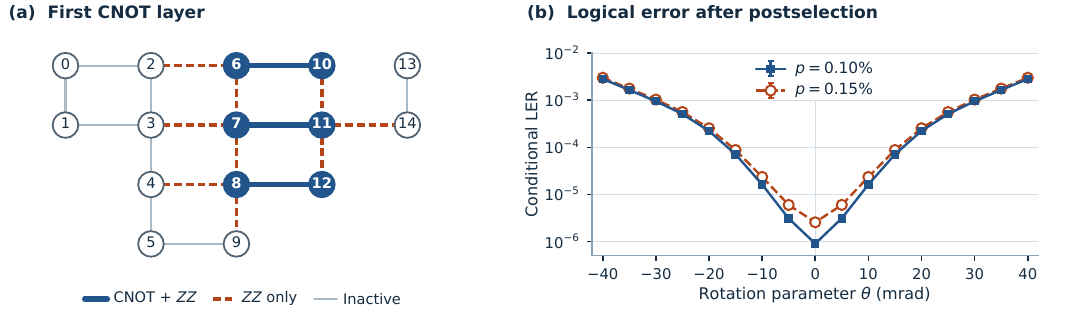}
\caption{Coherent noise in the $d=3$ MSC circuit.
(a) In the first CNOT layer, the three CNOT gates involve six qubits.
Twelve of the 20 couplings have at least one endpoint among these qubits.
We insert a $ZZ$ rotation on each of these 12 couplings.
(b) Conditional logical error rate versus $\theta$. We simulated
positive and negative angles independently. The pointwise 95\%
confidence intervals fit within the markers.}
\label{fig:noise}
\end{figure*}

In superconducting quantum processors, the frequency of a qubit
can depend on the state of a neighboring qubit. During a two-qubit
gate, this residual interaction may cause an unwanted conditional
phase even when the neighboring qubit does not participate in the
gate~\cite{krinner,kandala}. For example, an interaction Hamiltonian
$\hbar\zeta Z_u Z_v/4$ acting for a time $\tau$ gives rise to a
unitary $\exp(\I\theta Z_u Z_v)$ with $\theta=-\zeta\tau/4$.
Such a phase error can accumulate coherently over many gates.

Following Huang \emph{et al.}~\cite{camps}, we introduce $ZZ$
rotations in the CNOT layers. We first construct an undirected graph
$G$ by connecting two qubits if there is a physical CNOT gate
between them in the circuit. Let $S_\ell$ denote the set of
qubits involved in the CNOT gates of layer $\ell$. Immediately
after these gates and before applying the stochastic Pauli noise,
we apply
\begin{equation}
 U_\ell=\prod_{\substack{\{u,v\}\in E(G)\\
               \{u,v\}\cap S_\ell\ne\varnothing}}
             \exp(\I\theta Z_uZ_v).
 \label{eq:noise}
\end{equation}
Each edge occurs at most once in the product, even if both
endpoints are active. Figure~\ref{fig:noise}(a) gives an example.
All the factors commute within a layer. We use the same $\theta$
for every coupling, layer, and sample. We leave the ideal
verification at the end of MSC unchanged.

\begin{table}[t]
\caption{Physical circuits. The number after MSC or Mem.\ denotes
the code distance. The two $T$ counts include $T^\dagger$ gates
and refer to the noisy circuit and its ideal verification,
respectively. The latter includes both changes of basis around
the logical measurement.}
\label{tab:plans}
\toptab
\setlength{\tabcolsep}{3pt}
\begin{tabular*}{\columnwidth}{@{\extracolsep{\fill}}lrrrrr@{}}
\toprule
Circuit & Qubits & $T$ gates & CNOT layers & CNOTs & $ZZ$\\
\midrule
MSC 3 & 15 & 15+14 & 29 & 81 & 356 \\
MSC 5 & 42 & 53+38 & 70 & 477 & 2,150 \\
Mem. 3 & 17 & 0 & 12 & 72 & 264 \\
Mem. 5 & 49 & 0 & 20 & 400 & 1,540 \\
 
\bottomrule
\end{tabular*}
\end{table}

As shown in Table~\ref{tab:plans}, the $d=5$ MSC circuit contains
477 CNOT gates. Applying Eq.~\eqref{eq:noise} introduces 2,150
non-Clifford rotations, of which 1,673 act on pairs other than
the CNOT pairs of the same layer. In comparison, the noisy part of the
original circuit contains only 53 $T$ or $T^\dagger$ gates.
A direct expansion of each additional rotation as
$\cos\theta\, I+\I\sin\theta\, Z_uZ_v$ would give $2^{2150}$
terms before combining identical contributions.

To illustrate the magnitude of the error, consider two qubits
initially in $\ket{++}$. A single rotation gives
\begin{equation}
 \e^{\I\theta ZZ}\ket{++}=
 \cos\theta\ket{++}+\I\sin\theta\ket{--}.
 \label{eq:pair}
\end{equation}
For $\theta=0.02$ rad, the probability of obtaining $\ket{--}$
in an $X$-basis measurement is only $\sin^2\theta\simeq
\sci{4.00}{-4}$. If the same rotation is applied twice before
measurement, this probability becomes $\sin^2(2\theta)$, almost
four times as large. Applying the PTA to each rotation would
give $2\sin^2\theta\cos^2\theta$, exactly half the coherent
probability. It removes the interference between the two paths
to $\ket{--}$.

We use $\theta=0.02$ rad as a representative value and take
$\theta=0$ as a control. Our aim is to study the dependence on
a systematic phase error at fixed stochastic noise strength $p$.
We do not fit $\theta$ to a particular device.
For $d=3$ MSC, the conditional LER increases at every
5 mrad step away from zero in either direction for both values
of $p$ [Fig.~\ref{fig:noise}(b)]. For all 16 pairs of opposite
angles, the estimated conditional LERs differ by less than
1.8 pooled standard errors. At $p=0.1\%$, increasing $\theta$ from 0.01 to
0.02 rad raises the conditional LER from $\sci{1.62}{-5}$
to $\sci{2.23}{-4}$, a factor of 13.8. At $p=0.15\%$,
the same change in $\theta$ increases the conditional LER by
a factor of 10.8.

\section{New Optimization Techniques}\label{sec:optimizations}

In SOFT v3, we combine the generalized stabilizer tableau used
in SOFT and SymFT~\cite{soft,symft} with tensor network
contraction~\cite{generalized,stn,markov}. The tableau allows us to determine how each Pauli rotation
changes the measured parities. We then construct a tensor network
whose contraction gives the probabilities of the measurement
outcomes.

Recall that an $n$-qubit stabilizer tableau specifies a set of independent
stabilizers $S_1,\ldots,S_n$ and their corresponding destabilizers
$D_1,\ldots,D_n$. Let $\ket{S}$ be the common $+1$ eigenstate of
the $S_j$'s. An arbitrary state can be written as
\begin{equation}
 \ket{\psi}=\sum_{z\in\GF^n}\alpha_z
          D_1^{z_1}\cdots D_n^{z_n}\ket{S}.
 \label{eq:basis}
\end{equation}
A Clifford gate can be simulated by updating the tableau while
leaving the coefficients $\alpha_z$ unchanged. A Pauli operator
permutes the basis states up to phases. More explicitly, let $\ket{z}_S$
denote the basis state in Eq.~\eqref{eq:basis}. Then
\begin{equation}
 P\ket{z}_S=\I^a(-1)^{w\cdot z}\ket{z\oplus v}_S,
 \label{eq:tableau}
\end{equation}
where $v_j=1$ if $P$ anticommutes with $S_j$ and $w_j=1$
if $P$ anticommutes with $D_j$. The constant phase $\I^a$
is determined by the action of $P$ on $\ket{S}$.
Consequently, a rotation
$\exp(-\I\phi P)=\cos\phi\,I-\I\sin\phi\,P$ can increase the
number of nonzero coefficients by a factor of two.

\begin{figure*}[t]
\centering
\includegraphics[width=\textwidth]{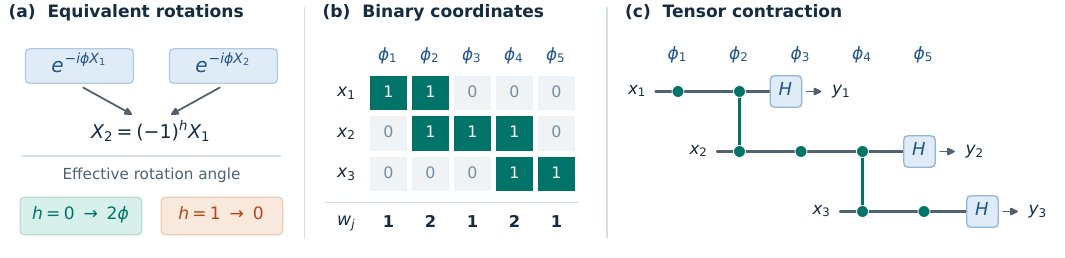}
\caption{Combining the generalized stabilizer tableau with tensor
network contraction. (a) Two rotations can induce the same change
in a measured parity. The eigenvalue of $X_1X_2$ determines whether
the two angles add or cancel. (b) A reduced program with three binary
coordinates and five rotations. A shaded entry indicates that the
corresponding phase depends on $x_i$. (c) The tensor network for
the same program. The horizontal lines carry binary indices. Each
$H$ denotes a Walsh transform followed by measurement. Although
there are three coordinates, at most two need to be stored simultaneously.}
\label{fig:network}
\end{figure*}

For the MSC circuit under coherent noise, explicitly storing all
the coefficients in Eq.~\eqref{eq:basis} can be prohibitively
expensive. However, Eq.~\eqref{eq:tableau} specifies the action
of a Pauli operator by two binary vectors and a phase. We can
use these vectors to determine which amplitudes contribute to
the same measurement outcome before evaluating any of them.
In the following, we describe how to carry out this calculation
and present four optimizations for the MSC and memory circuits.

\subsection{Reducing the dimension of the readout space}\label{sec:reduce}

The reduction requires a compiled program of commuting $X$-type
rotations with deferrable measurements. This is a condition on
the program in stabilizer coordinates. In the physical circuit,
conjugation by a CNOT from $c$ to $t$ maps $Z_cZ_t$ to $Z_t$,
so moving a $ZZ$ rotation across this gate changes its axis.

We use Tsim's ZX simplification and scheduling routines~\cite{tsim,tsimactive}
to obtain a Pauli-based program in the representation of
SymFT~\cite{symft}. In the reduced graph, phases act as local
$Z_q$ rotations on a graph state. To move the graph's internal
parity projections ahead of a rotation, the compiler can replace
$Z_q$ by $Z_q S$ for a product $S$ of graph stabilizers. If
$S\ket{\psi}=\ket{\psi}$ at that step and $[S,Z_q]=0$, then
\[
 \e^{-\I\phi Z_q S}\ket{\psi}=\e^{-\I\phi Z_q}\ket{\psi}.
\]
The product is chosen so that the new axis commutes with the
projections. A Clifford change of basis then maps the projected
stabilizer state to $\ket{0}^{\otimes n}$, where $n$ can differ
from the physical qubit count. These internal projections are
distinct from MSC postselection. Every detector remains an
output of the sampler.

Clifford conjugation preserves commutators. The freedom to
change axes comes from equivalence on the input state at each
step. We check that every resulting axis has $w=0$ in
Eq.~\eqref{eq:tableau}. Absorbing the sign into $\phi$ gives $\exp(-\I\phi X^v)$ with $X^v=\prod_k X_k^{v_k}$.
At compile time we require $v\cdot z=0$ for the $Z$ mask $z$
of every earlier measurement, so each such measurement can
be deferred. We also require every measurement's $X$ mask to
be orthogonal to all measurement $Z$ masks over $\GF$. All six
programs in Table~\ref{tab:reduction} pass these tests at both
values of $p$. If a test fails, this reduction does not apply.
Pauli frame updates are allowed. An anticommuting Pauli reverses
a rotation angle, so its sign is tracked by a parity of the
original fault bits. All four bits
of a two-qubit Pauli error are drawn from one physical channel.
Adaptive changes of the rotation axis need not admit this form.

Let $R$ be the binary matrix whose rows are the $Z$ components
of the measured Pauli operators. Applying $X^v$ changes the
measurement outcomes by $Rv$ over $\GF$. Consider, for example,
the two commuting measurements $Z_1Z_2$ and $X_1X_2$ in
Fig.~\ref{fig:network}(a). Both $X_1$ and $X_2$ flip the first
measurement and leave the second unchanged. Once the eigenvalue
$(-1)^h$ of $X_1X_2$ is fixed, $X_2$ acts as $(-1)^hX_1$ in
this subspace. Two rotations of angle $\phi$ about $X_1$ and
$X_2$ thus reduce to one rotation of angle
$[1+(-1)^h]\phi$. Starting from $\ket{00}$, the probability of
obtaining $-1$ for $Z_1Z_2$ conditioned on $h$ is
$\sin^2(2\phi)$ for $h=0$ and zero for $h=1$.

More generally, let the columns of $K$ form a basis of $\ker R$.
The operators $X^{K_j}$ commute with every rotation and every
retained measurement. Since the compiled input is $\ket{0}^{\otimes n}$,
their eigenvalue labels $h_j$ are independent uniform bits.
For a linear right inverse $L$ on the image of $R$, write
\begin{equation}
 v=L(Rv)\oplus Kc_v .
 \label{eq:quotient}
\end{equation}
The second term contributes the sign $(-1)^{h\cdot c_v}$ to
the angle. The compiler verifies that the $X$ part of each
measurement also lies in $\ker R$. Its contribution to the
measurement outcome is therefore a known parity of $h$.
A rotation with $Rv=0$ contributes only a global phase within the
chosen subspace. We combine rotations
with the same nonzero $Rv$ by summing their signed angles.

For example, the compiled $d=5$ MSC circuit with coherent noise
has 79 binary coordinates. Fourteen of these can be sampled as
the labels $h$. Of the 2,067 rotations in the compiled program,
27 contribute only global phases, and the remaining 2,040
rotations reduce to 657 distinct axes on 65 coordinates.
In this calculation the 107 detectors and the logical observable
are all retained.

\subsection{Optimizing the tensor network contraction order}\label{sec:width}

\begin{table}[t]
\caption{Reduction of the compiled circuits. Of the $n$ stabilizer
coordinates, $k=\dim\ker R$ are sampled as independent bits.
The remaining $r$ coordinates are contracted. The $m_0$ Pauli
rotations in the compiled circuit have $m$ distinct nonzero
images. The maximum number of active indices is $w_{\max}$.}
\label{tab:reduction}
\toptab
\setlength{\tabcolsep}{2.5pt}
\begin{tabular*}{\columnwidth}{@{\extracolsep{\fill}}lrrrrrrr@{}}
\toprule
Circuit & $\theta$ (mrad) & $n$ & $k$ & $r$ & $m_0$ & $m$ & $w_{\max}$\\
\midrule
MSC 3 & 20 & 22 & 8 & 14 & 364 & 96 & 8 \\
MSC 5 & 20 & 79 & 14 & 65 & 2,067 & 657 & 15 \\
Mem. 3 & 20 & 21 & 4 & 17 & 252 & 66 & 6 \\
Mem. 5 & 20 & 97 & 24 & 73 & 1,420 & 404 & 16 \\
\midrule
MSC 3 & 0 & 6 & 1 & 5 & 29 & 22 & 4 \\
MSC 5 & 0 & 16 & 1 & 15 & 91 & 72 & 6 \\
 
\bottomrule
\end{tabular*}
\end{table}

Let $V$ denote the matrix of distinct nonzero images $Rv$.
We choose $r=\rank V$ independent coordinates and factor
$V=A[a_1,\ldots,a_m]$ over $\GF$. Given a Pauli fault pattern
$f$ and the labels $h$, let $\phi_j$ be the resulting signed
angles. In the $X$ basis each rotation is diagonal. Transforming
back to the computational basis, we obtain
\begin{align}
 \psi_y &= 2^{-r}\!\!\sum_{x\in\GF^r}(-1)^{x\cdot y}
                 \prod_{j=1}^m \e^{-\I\phi_j(-1)^{a_j\cdot x}},
 \label{eq:amplitude}\\
 o &= b(f,h)\oplus Ay,\qquad \Pr(y\mid f,h)=|\psi_y|^2 .
 \label{eq:record}
\end{align}
Here $o$ is the measurement record and $b$ contains the known
parity offsets. The complex contributions to the same $y$ are
summed before taking the modulus squared.

We checked Eqs.~\eqref{eq:amplitude} and~\eqref{eq:record}
by directly simulating the 15 physical qubits of the $d=3$
MSC circuit. For each of five fixed Pauli fault patterns, we
computed the probabilities of all $2^{21}$ output records
with and without the $ZZ$ rotations. The maximum absolute
difference between the two methods was less than
$\sci{1.06}{-14}$ over the ten distributions.

Figures~\ref{fig:network}(b) and (c) illustrate the contraction
of Eq.~\eqref{eq:amplitude}. An index $x_i$ is introduced at the
first rotation involving it. At its last occurrence, we can apply
the Walsh transform and measure $y_i$ immediately. For instance,
after the second rotation, the two entries $u$ and $v$ of the
partial state corresponding to $x_1=0$ and $1$ give
$(u+v)/\sqrt{2}$ and $(u-v)/\sqrt{2}$. We sum the squared
moduli of each branch over $x_2$, sample the outcome according
to these two weights, and keep the corresponding normalized
state. No subsequent rotation involves $x_1$. We can therefore
reuse its storage for $x_3$.

Since the rotations commute, we are free to change their order.
Moreover, for each order we can change the basis of the columns
of $A$. We use binary elimination to obtain a minimal-span
form~\cite{trellis}, in which distinct rows start and end at
distinct columns. The number of indices required at column $j$ is
\begin{equation}
 w_j=\rank V_{\leq j}+\rank V_{\geq j}-r .
 \label{eq:width}
\end{equation}
The first rank counts the rows starting at or before column $j$,
and the second counts those ending at or after $j$. The rows
counted twice are precisely the active ones. Equation~\eqref{eq:width} allows
us to compare candidate permutations by binary elimination alone.
We generate candidate orders by moving and reversing blocks of
columns and by grouping columns that involve the same indices.
We use $\max_j w_j$ to limit the size of the state vector
and $\sum_j2^{w_j}$ to estimate the number of entries processed
during contraction. This search is performed once for a circuit.
It need not find an optimal order.

\begin{figure}[t]
\centering
\includegraphics[width=\columnwidth]{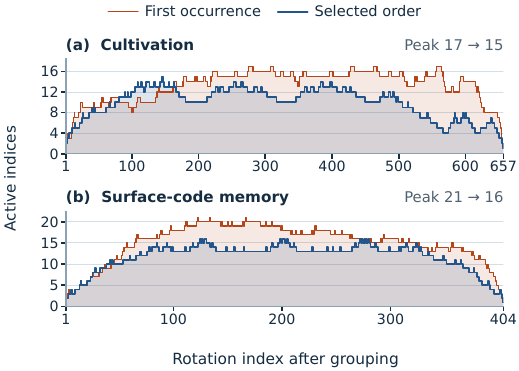}
\caption{Number of active binary indices during contraction with
coherent noise. We compare the order in which the axes first occur
in the compiled circuit with the order selected by SOFT v3.
Both orders use the same minimal-span construction.}
\label{fig:width}
\end{figure}

Table~\ref{tab:reduction} lists the sizes of the tensor networks
obtained for the different circuits. At $d=5$, keeping all 65
binary indices of MSC with coherent noise would require
$2^{65}$ complex numbers. With the order used by SOFT v3, the
largest intermediate state contains only $2^{15}$ complex
numbers, or 512\,KiB in double precision.

Figure~\ref{fig:width} shows the effect of reordering. For the
$d=5$ MSC circuit, the maximum width decreases from 17 to 15,
and $\sum_j2^{w_j}$ decreases from 19.4 million to 2.21 million.
For the $d=5$ memory circuit, the corresponding widths are 21
and 16, reducing the largest intermediate vector by a factor
of 32. The same order can be used for both values of $p$.

To isolate the effect of the contraction order, we implemented
a generic kernel that applies one rotation at a time on one
CPU core. We disabled the reuse of states
described below. At $p=0.1\%$, changing the order alone sped up
this kernel by a factor of \bench{MscOrderA} for $d=5$ MSC and
\bench{MemOrderA} for $d=5$ memory. At $p=0.15\%$, the
corresponding factors were \bench{MscOrderB} and \bench{MemOrderB}. Since the two orders generally give different
bases, we checked the probabilities of obtaining the same
output record for fixed $f$ and $h$ in both bases. The maximum
relative difference was below $10^{-12}$ in 1,024 such tests.

\subsection{Reusing conditional quantum states}\label{sec:reuse}

In a Monte Carlo simulation, the same circuit is simulated
repeatedly with different Pauli errors. An error that first
changes the sign of the last rotation in Fig.~\ref{fig:network}(c)
has no effect on the state immediately after measuring $y_1$.
More generally, two samples with different Pauli errors may
give exactly the same conditional state at an intermediate step.
It suffices that the signs of all rotations up to this step and
the preceding measurement outcomes agree.

We further reduce the number of states to be stored by using a
symmetry of Eq.~\eqref{eq:amplitude}. Conjugating all rotations
by $Z^s$ multiplies the sign of the $j$th rotation by
$(-1)^{s\cdot a_j}$. Both the initial state and the final
measurement probabilities are invariant under this operation.
By choosing independent axes in their order of appearance, we
can fix the signs on these axes and update the remaining signs
by binary elimination. Each transformed sign depends only on
the signs encountered up to that point.

\begin{figure*}[t]
\centering
\includegraphics[width=\textwidth]{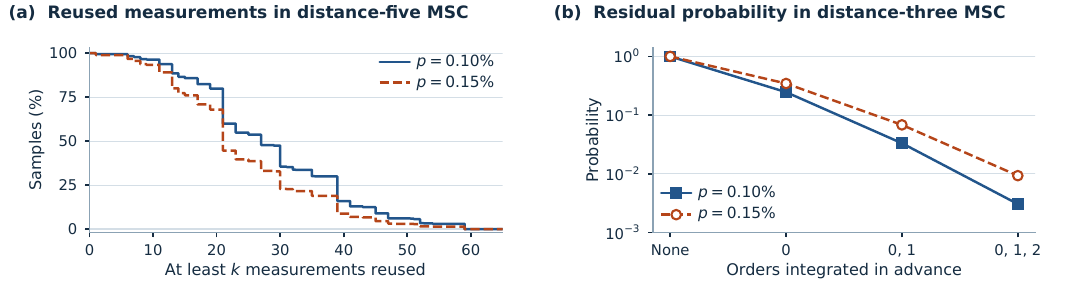}
\caption{Avoiding repeated contractions for MSC with coherent noise.
(a) Fraction of attempts for which a stored conditional state
accounts for at least $k$ of the 65 binary measurements in the
$d=5$ circuit.
(b) Exact probability of evaluating the $d=3$ circuit at sampling
time, as we include successive orders of the sign-changing
increments in the probability table.}
\label{fig:savings}
\end{figure*}

For frequently occurring sign patterns, we precompute the
conditional probabilities of successive measurements and store
them in a tree. Each path from the root specifies the signs and
the outcomes of these measurements. We also store the complex
state vectors at selected nodes. To generate a sample, we follow
the path determined by the signs for this sample and draw the
outcomes using the probabilities stored along the path. When the
path ends, we resume the contraction from the last available
state, keeping the random numbers already drawn. If no state
is available, we start from the initial state. The choice of
which states to store affects only the simulation time and memory
usage.

For $d=5$ MSC at $p=0.1\%$, a stored state covers an average
of 27.6 of the 65 measurements
[Fig.~\ref{fig:savings}(a)]. Increasing $p$ to $0.15\%$ reduces this
number to 23.4. To measure the resulting speedup, we disabled
the lookup of stored states and replayed the same random
streams. For MSC the output records agreed bit for bit. Reuse
increased throughput by factors of \bench{MscReuseA} and
\bench{MscReuseB}, respectively (Table~\ref{tab:ablation}).
For $d=5$ memory the corresponding factors were
\bench{MemReuseA} and \bench{MemReuseB}.

\subsection{Integrating low-order fault probabilities}\label{sec:integrate}

\begin{table}[t]
\caption{Effect of precomputation on MSC at $20$ mrad.
Median rates are in attempts per second on one CPU core, with
$\mathrm{k}=10^3$ and $\mathrm{M}=10^6$. Speedups are relative
to the first rate in each row. The fully optimized entries
($J\leq 2$ and With) are the same measurements as in
Table~\ref{tab:cpu}.}
\label{tab:ablation}
\toptab
\setlength{\tabcolsep}{2pt}
\begin{tabular*}{\columnwidth}{@{\extracolsep{\fill}}rrrrr@{}}
\toprule
\multicolumn{5}{@{}l}{(a) $d=3$, integration of fault probabilities}\\[2pt]
$p$ (\%) & None & $J\leq 1$ & $J\leq 2$ & Speedup \\
\midrule
0.10 & 1.93\,M & 47.9\,M & 284\,M & $147\times$ \\
0.15 & 1.90\,M & 23.9\,M & 131\,M & $69.0\times$ \\
 
\midrule
\multicolumn{5}{@{}l}{(b) $d=5$, reuse of conditional states}\\[2pt]
$p$ (\%) & Without & With & Mean depth & Speedup\\
\midrule
0.10 & 15.0\,k & 31.4\,k & 27.6 & $2.09\times$ \\
0.15 & 14.7\,k & 25.3\,k & 23.4 & $1.72\times$ \\
 
\bottomrule
\end{tabular*}
\end{table}

For the $d=3$ MSC circuit the entire output consists of 21 bits.
It is therefore feasible to store a probability table indexed
by the measurement record. The difficulty is that even this
small circuit contains 518 stochastic noise channels. We exploit
the fact that at small $p$ most samples contain very few faults.

Consider a Pauli channel with $D$ possible outcomes, where
$D$ is 2, 4, or 16. Each nonidentity outcome has probability
$q/(D-1)$ and the identity has probability $1-q$. We assign
to each nonzero binary label an independent Poisson random
variable of mean
\begin{equation}
 \lambda=-\frac{1}{D}\log\!\left(1-\frac{Dq}{D-1}\right).
 \label{eq:poisson}
\end{equation}
We add a label modulo two as many times as indicated by its
random variable. To see why this gives the correct Pauli channel,
consider any nonzero parity of the label. Exactly $D/2$ labels
flip the parity. The expectation of its sign is therefore
$\exp(-D\lambda)=1-Dq/(D-1)$, the same as in the original
channel. Equality for all parities determines the distribution.

We now separate the increments that change only the offset
$b$ in Eq.~\eqref{eq:record}. If increments with offset $v$
have total mean $\nu$, they flip $o$ to $o\oplus v$ with
probability $(1-\exp(-2\nu))/2$. We can include all orders
of these increments by pairwise additions of probabilities.
For the remaining increments, let $J$ denote their total number.
Since the Poisson variables are independent, $J$ is also Poisson
distributed with mean equal to the sum of the corresponding
$\lambda$'s. For example, this mean is 0.283 for $d=3$ MSC at
$p=0.1\%$ with coherent noise.

We precompute the contributions with $J=0,1,2$ for the $d=3$
circuits at $\theta=0.02$ rad. For each order, we enumerate
the multisets of increments, including repeated increments
at the same location. Whenever two multisets give the same
rotation signs, we can use the same Walsh transform and apply
the two offsets separately. Averaging over $h$ gives the
contribution of this order to the probability of each record.

With probability $\Pr(J\leq2)$, we draw a record directly
from the normalized table. Otherwise, we draw $J$ conditioned
on $J\geq3$, sample the corresponding increments, and contract
the tensor network. Thus a sample can contain arbitrarily many
faults. All coherent rotations are included at every order.
Only the stochastic noise channels enter Eq.~\eqref{eq:poisson}.

Figure~\ref{fig:savings}(b) shows the probability of entering
the remaining part of the calculation. For $d=3$ MSC this
probability is only $0.306\%$ at $p=0.1\%$ and $0.932\%$ at
$p=0.15\%$. To measure the effect of this optimization, we
varied the number of orders included in the table, using the
same code for contractions in all three cases. As shown in
Table~\ref{tab:ablation}(a), including $J=0,1$ increases the
rate by a factor of \bench{FirstGain} at $p=0.1\%$. With
$J=2$ included, the speedups over direct contraction reach
$\bench{IntegrationA}\times$ at $p=0.1\%$ and
$\bench{IntegrationB}\times$ at $p=0.15\%$. For the
additional nonzero angles in Fig.~\ref{fig:noise}(b) we include
only $J=0,1$ to reduce the preparation time.

For pure Pauli noise, we include the $J=3$ contribution as well
for $d=3$ MSC. In the $d=5$ MSC circuit, each $T$ or $T^\dagger$
gate contributes a rotation of angle $\pm\pi/8$ in our convention.
For this circuit we verify on all $2^{15}$ inputs $x$ in
Eq.~\eqref{eq:amplitude} that the nominal phases cancel up to a
global phase. Reversing one sign contributes a factor of
$\I^{\pm(a_j\cdot x)}$ up to a global phase. Since
$u\oplus v=u+v-2uv$ for bits $u,v$, a parity is a quadratic
polynomial modulo four with even cross terms. The product of
these factors therefore has the form $\I^{Q(x)}$ for such a
quadratic polynomial $Q$. Its squared Walsh transform is
uniform on an affine subspace~\cite{dehaene}, from which we
sample by binary elimination.
For the memory circuits with pure Pauli noise all faults act
directly on the recorded bits. We tabulate the resulting
distribution at $d=3$ and sample the sparse set of Pauli
increments at $d=5$.

\section{Numerical Results}\label{sec:results}
\subsection{Experimental setup}\label{sec:setup}

We performed our experiments on a workstation equipped with an AMD
Ryzen Threadripper PRO 7985WX CPU (64 physical cores) and an NVIDIA
GeForce RTX 5090 GPU (32\,GB). We compiled the CPU and GPU
implementations of SOFT v3 with GCC 13 and CUDA 12.8,
respectively. We use double-precision complex numbers for the
state vectors in SOFT v3. Exactness here refers to the
simulated probability distribution in exact arithmetic. The
results are subject to floating-point errors and statistical
fluctuations.

We considered the four circuits in Table~\ref{tab:plans}. For
MSC, we used the unitary injection and cultivation circuits of
Gidney \emph{et al.}~\cite{cultivation} with the $T$-gate
implementation used in the Clifft benchmark~\cite{clifft}.
The $d=3$ and $d=5$ circuits contain 15 and 42 physical qubits,
respectively. As in our previous simulation~\cite{soft}, we
stop before the escape stage. The ideal final measurement checks
the logical $T$ state and the stabilizers of the code. In the
physical circuit we apply two-qubit depolarizing noise after
CNOT gates, flip errors after resets and before measurements,
and single-qubit depolarizing noise on the remaining qubits,
including idle qubits. The measured qubits also undergo the
scheduled depolarization following readout. Each of these
channels has error probability $p$.

For the surface code, we used the rotated $X$-memory circuits
generated by Stim~\cite{stim} with three rounds of syndrome
extraction at $d=3$ and five rounds at $d=5$.
Following the relative noise strengths of Ref.~\cite{camps},
we set the CNOT, Hadamard, reset, and measurement error
probabilities to $p$, $0.1p$, $2p$, and $5p$, respectively.
Idle qubits are noiseless in the stochastic model for memory.
For both families of circuits we set $p$ to $0.1\%$ and
$0.15\%$. At fixed $p$, we vary only $\theta$ in Eq.~\eqref{eq:noise}.
For the $d=5$ memory at $p=0.1\%$, we verified that the circuit with
coherent noise gives the same compiled measurement program,
detector and observable parities, and stochastic error model
as the circuit provided by the authors of Ref.~\cite{camps}.
We repeated this check after scaling the stochastic error
probabilities in their circuit by a factor of 1.5.

The contraction width determines how we parallelize the
simulation. For the $d=3$ circuits with coherent noise, one GPU
thread can generate a sample from the probability table.
We collect the samples that require further computation in a
queue and process them in a separate kernel. At $d=5$ with
coherent noise, the state vector is much larger. We distribute its
entries over the threads in a CUDA block and sum the branch
probabilities in parallel. On the CPU we use AVX-512 instructions to update
eight double-precision entries at a time.

For the preprocessing in Sec.~\ref{sec:reduce}, we used
Tsim 1.0.0. For the comparison of sampling rates, we tested
Tsim 1.1.0 and Clifft 0.15.0, together with the development
versions at commits \texttt{b6fbb2d} and \texttt{a98ccab},
respectively. We used Magna 0.2.0 and SOFT v3 at commit
\texttt{30dc2ef} with the Pauli memory implementations
described in Sec.~\ref{sec:integrate}. We also tested
xtim~\cite{xtim}, which compiles an extended detector error
model. We used its flat sampler in version 5.0.0 compiled for
the host CPU and the experimental CUDA backend of version 4.4.0 on the GPU.
Neither Magna nor these versions of xtim supported the
additional $ZZ$ rotations.

We measure steady-state throughput in attempts per second,
including all attempts subsequently discarded. Unless marked
as counts only, each attempt returns all detectors and the
logical bit in host memory. We time the native output layout,
including any conversion to detector parities and GPU-to-host
transfer. We exclude compilation, precomputation, warm-up,
disk I/O and decoding.

We fixed the configurations in preliminary trials.
To minimize the effect of fluctuations in CPU load, we ran
the benchmarks sequentially in forward and reverse order
with fixed CPU affinity on the shared workstation.
We report the median of 14 batch rates, seven after a warm-up
batch in each order. For the 64-core comparisons, we use the
higher of the two build medians for Clifft and Tsim with $ZZ$
noise, and of two batch configurations for xtim under Pauli noise.
We use Philox in SOFT v3~\cite{philox} and separate the streams for timing
from those for estimating logical error rates.

To estimate the break-even point for precomputation, we timed
table construction and both sampling methods on the same eight
physical CPU cores. For $d=3$ MSC at $p=0.1\%$ and $20$ mrad,
building the \bench{BuildMiB}\,MiB table from the compiled plan
took $T=\bench{BuildSeconds}$ seconds. Direct contraction
delivered $R_0=\text{\bench{DirectEight}}$ complete records per
second. With the table, the rate rose to
$R=\text{\bench{FullEight}}$ records per second.

Excluding setup common to both SOFT v3 implementations, we
estimate the wall times for $N$ attempts as $N/R_0$ and
$T+N/R$, respectively. Equating these times and using the
unrounded measurements gives
\[
 N_\star=\frac{T}{1/R_0-1/R}\simeq \bench{Cross}
 \text{ attempts}.
\]
For $10^8$ attempts, the estimated times are \bench{SmallDirect}
seconds for direct contraction and \bench{SmallFull} seconds
with the table, including construction. At $10^{11}$ attempts,
the corresponding totals are \bench{LargeDirect} hours and
\bench{LargeFull} minutes.

For each $d=5$ circuit with $ZZ$ noise, the
stored states occupy 5.91--5.99\,GiB per configuration. Once
the branches were selected, construction and writing to a RAM
disk took 9.88--15.4 seconds per set on eight CPU cores.

\subsection{Simulation on CPUs}\label{sec:cpu}

\begin{table}[t]
\caption{Steady-state rates on one CPU core in attempts per second.
The value of $p$ is given in percent. The ratio divides the SOFT v3
rate by the highest measured rate among the other simulators.
Ratios use unrounded medians. Boldface marks the highest rate. A dash denotes an
unavailable rate or ratio. Here and below, k, M, and G denote
$10^3$, $10^6$, and $10^9$, respectively.}
\label{tab:cpu}
\toptab
\setlength{\tabcolsep}{1.2pt}
\begin{tabular*}{\columnwidth}{@{\extracolsep{\fill}}lrrrrrrr@{}}
\toprule
Circuit & $p$ & SOFT v3 & Tsim & Clifft & Magna & xtim & Ratio\\
\midrule
\multicolumn{8}{@{}l}{\emph{Pauli and $ZZ$ noise ($\theta=0.02$ rad)}} \\[1pt]
MSC 3 & 0.10 & \textbf{284\,M} & 54.7\,k & 362\,k & \textemdash & \textemdash & $785\times$ \\
 & 0.15 & \textbf{131\,M} & 43.9\,k & 287\,k & \textemdash & \textemdash & $457\times$ \\
\addlinespace[1.6pt]
MSC 5 & 0.10 & \textbf{31.4\,k} & 7.22 & 115 & \textemdash & \textemdash & $272\times$ \\
 & 0.15 & \textbf{25.3\,k} & 7.20 & 112 & \textemdash & \textemdash & $227\times$ \\
\addlinespace[1.6pt]
Mem. 3 & 0.10 & \textbf{578\,M} & 1.25\,M & 739\,k & \textemdash & \textemdash & $461\times$ \\
 & 0.15 & \textbf{494\,M} & 1.00\,M & 725\,k & \textemdash & \textemdash & $492\times$ \\
\addlinespace[1.6pt]
Mem. 5 & 0.10 & \textbf{5.95\,k} & 0.787 & 119 & \textemdash & \textemdash & $49.9\times$ \\
 & 0.15 & \textbf{5.62\,k} & 0.782 & 129 & \textemdash & \textemdash & $43.7\times$ \\
\midrule
\multicolumn{8}{@{}l}{\emph{Pauli noise ($\theta=0$)}} \\[1pt]
MSC 3 & 0.10 & \textbf{738\,M} & 21.5\,M & 26.6\,M & 61.6\,k & 49.2\,M & $15.0\times$ \\
 & 0.15 & \textbf{632\,M} & 18.1\,M & 21.0\,M & 59.1\,k & 36.1\,M & $17.5\times$ \\
\addlinespace[1.6pt]
MSC 5 & 0.10 & \textbf{23.5\,M} & 592\,k & 4.57\,M & 18.4\,k & 7.90\,M & $2.98\times$ \\
 & 0.15 & \textbf{13.6\,M} & 402\,k & 3.39\,M & 16.9\,k & 5.72\,M & $2.39\times$ \\
\addlinespace[1.6pt]
Mem. 3 & 0.10 & \textbf{833\,M} & 158\,M & 103\,M & 109\,k & 199\,M & $4.19\times$ \\
 & 0.15 & \textbf{734\,M} & 111\,M & 94.4\,M & 109\,k & 166\,M & $4.41\times$ \\
\addlinespace[1.6pt]
Mem. 5 & 0.10 & 57.8\,M & 32.3\,M & 29.9\,M & 70.0\,k & \textbf{69.2\,M} & $0.836\times$ \\
 & 0.15 & 43.2\,M & 22.7\,M & 23.2\,M & 68.7\,k & \textbf{52.1\,M} & $0.830\times$ \\
 
\bottomrule
\end{tabular*}
\end{table}

For $d=3$ MSC with $ZZ$ rotations, SOFT v3 generates
\bench{TableRateA} million complete records per second at
$p=0.1\%$ and \bench{TableRateB} million at $0.15\%$
(Table~\ref{tab:cpu}). As $p$ increases, a larger fraction
of the attempts requires explicit contraction
[Fig.~\ref{fig:savings}(b)].

Increasing the distance to 5 raises the maximum width from
8 to 15 and the number of distinct axes from 96 to 657. Even
with conditional state reuse, one core generates
\bench{ScaleOne} records per second at $p=0.1\%$.
The speedups over Clifft are $\bench{CoreFive}\times$ and
$\bench{CoreFiveB}\times$ at the two noise strengths.
For memory with $ZZ$ rotations, the fastest reference is
Tsim at $d=3$ and Clifft at $d=5$.

\begin{table}[t]
\caption{Steady-state MSC rates on 64 physical CPU cores at
$p=0.1\%$ in attempts per second.
The first four rows include all detector and observable bits
in host memory. The last two rows compare accumulation of
counts with SymFT. Ratios use only entries in the same row.}
\label{tab:native}\label{tab:coherent}
\toptab
\setlength{\tabcolsep}{1.2pt}
\begin{tabular*}{\columnwidth}{@{\extracolsep{\fill}}rrrrrrrr@{}}
\toprule
$d$ & $\theta$ (mrad) & SOFT v3 & Tsim & Clifft & xtim & SymFT & Ratio\\
\midrule
\multicolumn{8}{@{}l}{\emph{Full records in host memory}} \\[1pt]
3 & 20 & \textbf{7.75\,G} & 1.41\,M & 8.85\,M & \textemdash & \textemdash & $875\times$ \\
5 & 20 & \textbf{1.34\,M} & 235 & 4.19\,k & \textemdash & \textemdash & $321\times$ \\
3 & 0 & \textbf{8.38\,G} & 114\,M & 544\,M & 685\,M & \textemdash & $12.2\times$ \\
5 & 0 & \textbf{1.05\,G} & 16.8\,M & 139\,M & 257\,M & \textemdash & $4.10\times$ \\
\midrule
\multicolumn{8}{@{}l}{\emph{In-memory counts only}} \\[1pt]
3 & 0 & \textbf{43.9\,G} & \textemdash & \textemdash & \textemdash & 128\,M & $344\times$ \\
5 & 0 & \textbf{1.15\,G} & \textemdash & \textemdash & \textemdash & 24.6\,M & $46.8\times$ \\
 
\bottomrule
\end{tabular*}
\end{table}

On 64 physical cores at $p=0.1\%$, Clifft is the fastest
reference for MSC with $ZZ$ rotations. SOFT v3 delivers full
records $\bench{WideThree}\times$ and $\bench{WideFive}\times$
as fast at $d=3$ and $5$, respectively
(Table~\ref{tab:coherent}). These ratios compare the same
output on the same number of cores.

For pure Pauli noise, xtim is the fastest reference on one
core across all eight inputs. SOFT v3 achieves
$\bench{PauliMinThree}$--$\bench{PauliMaxThree}$ times its
throughput for $d=3$ MSC, $\bench{PauliMinFive}$--$\bench{PauliMaxFive}$
times for $d=5$ MSC and $\bench{PauliMinSmallMem}$--$\bench{PauliMaxSmallMem}$
times for $d=3$ memory. For $d=5$ memory, xtim leads at both
strengths. At $p=0.1\%$, SOFT v3 and xtim return
\bench{SoftMem} and \bench{XtimMem} million records per second,
respectively. The SOFT v3 to xtim ratios are
$\bench{PauliMemA}$ at $0.1\%$ and $\bench{PauliMemB}$ at $0.15\%$.

On 64 cores the Pauli MSC speedups at $p=0.1\%$ are
$\bench{RecordGainThree}\times$ and $\bench{RecordGainFive}\times$
for full records. To compare with SymFT, we also accumulated
accepted attempts and logical errors in memory without returning
individual records. Under this output convention, SOFT v3
achieves $\bench{SymThree}\times$ and $\bench{SymFive}\times$
the throughput of SymFT. We keep the two comparisons separate.

\subsection{Simulation on GPUs}\label{sec:gpu}

\begin{table}[t]
\caption{Steady-state rates on one RTX 5090 GPU, including data
transfer to the host. Units and ratios follow Table~\ref{tab:cpu}.}
\label{tab:gpu}
\toptab
\setlength{\tabcolsep}{1.2pt}
\begin{tabular*}{\columnwidth}{@{\extracolsep{\fill}}lrrrrrrr@{}}
\toprule
Circuit & $p$ & SOFT v3 & Tsim & Clifft & Magna & xtim & Ratio\\
\midrule
\multicolumn{8}{@{}l}{\emph{Pauli and $ZZ$ noise ($\theta=0.02$ rad)}} \\[1pt]
MSC 3 & 0.10 & \textbf{2.18\,G} & \textemdash & 735\,k & \textemdash & \textemdash & $2{,}970\times$ \\
 & 0.15 & \textbf{1.69\,G} & \textemdash & 735\,k & \textemdash & \textemdash & $2{,}300\times$ \\
\addlinespace[1.6pt]
MSC 5 & 0.10 & 766\,k & \textemdash & \textemdash & \textemdash & \textemdash & \textemdash \\
 & 0.15 & 610\,k & \textemdash & \textemdash & \textemdash & \textemdash & \textemdash \\
\addlinespace[1.6pt]
Mem. 3 & 0.10 & \textbf{2.52\,G} & \textemdash & 2.53\,M & \textemdash & \textemdash & $997\times$ \\
 & 0.15 & \textbf{2.48\,G} & \textemdash & 2.53\,M & \textemdash & \textemdash & $981\times$ \\
\addlinespace[1.6pt]
Mem. 5 & 0.10 & \textbf{116\,k} & \textemdash & 1.03\,k & \textemdash & \textemdash & $113\times$ \\
 & 0.15 & \textbf{112\,k} & \textemdash & 1.03\,k & \textemdash & \textemdash & $109\times$ \\
\midrule
\multicolumn{8}{@{}l}{\emph{Pauli noise ($\theta=0$)}} \\[1pt]
MSC 3 & 0.10 & \textbf{2.61\,G} & 60.3\,k & 8.86\,M & 4.64\,M & 2.11\,G & $1.24\times$ \\
 & 0.15 & \textbf{2.57\,G} & 59.6\,k & 8.86\,M & 4.58\,M & 2.03\,G & $1.26\times$ \\
\addlinespace[1.6pt]
MSC 5 & 0.10 & \textbf{1.17\,G} & \textemdash & 229\,k & 1.16\,M & 505\,M & $2.32\times$ \\
 & 0.15 & \textbf{1.08\,G} & \textemdash & 229\,k & 1.07\,M & 459\,M & $2.36\times$ \\
\addlinespace[1.6pt]
Mem. 3 & 0.10 & \textbf{2.77\,G} & \textemdash & 15.4\,M & 1.24\,G & 2.30\,G & $1.20\times$ \\
 & 0.15 & \textbf{2.67\,G} & \textemdash & 15.4\,M & 1.22\,G & 2.27\,G & $1.18\times$ \\
\addlinespace[1.6pt]
Mem. 5 & 0.10 & \textbf{1.31\,G} & \textemdash & 1.76\,M & 199\,M & 585\,M & $2.24\times$ \\
 & 0.15 & \textbf{1.23\,G} & \textemdash & 1.76\,M & 195\,M & 584\,M & $2.11\times$ \\
 
\bottomrule
\end{tabular*}
\end{table}

\begin{figure}[t]
\centering
\includegraphics[width=\columnwidth]{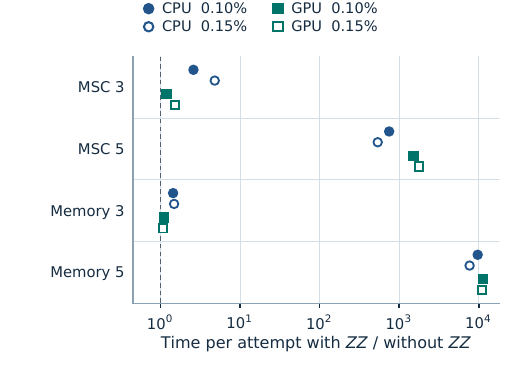}
\caption{Increase in SOFT v3 sampling time per attempt when
adding $ZZ$ rotations at fixed $p$. Each point is the ratio of
the Pauli rate to the rate with $ZZ$ noise on the same device.
Both rates use the batches in Tables~\ref{tab:cpu} and~\ref{tab:gpu}.
Bars show the range
obtained by dividing the lower quartile of
one rate by the upper quartile of the other and vice versa.
Some bars are narrower than the markers.}
\label{fig:cost}
\end{figure}

\begin{figure*}[t]
\centering
\includegraphics[width=\textwidth]{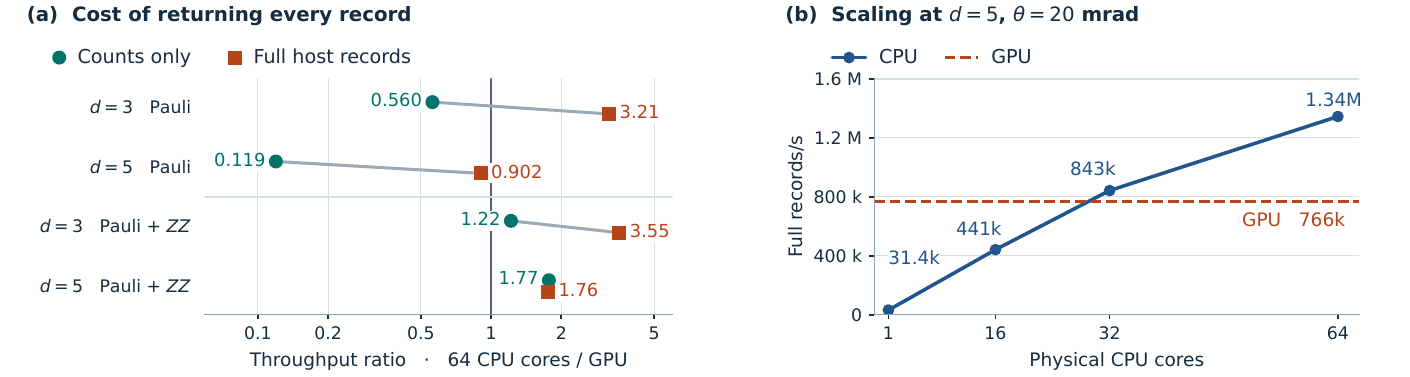}
\caption{SOFT v3 sampling of MSC at $p=0.1\%$.
(a) Ratio of the rate on 64 CPU cores to that on one RTX 5090.
Both runs count accepted attempts and logical errors. Only the squares
include writing the complete records to host memory.
(b) Full records with identical random streams and batch size.
The endpoints and dashed GPU line use the same medians as
Tables~\ref{tab:cpu}, \ref{tab:coherent} and~\ref{tab:gpu}.}
\label{fig:hardware}
\end{figure*}

At $p=0.1\%$, the RTX 5090 generates \bench{GpuSmall} billion
records per second for $d=3$ MSC with $ZZ$ rotations
(Table~\ref{tab:gpu}). The speedups over Clifft are
$\bench{GpuSpeedA}\times$ at $0.1\%$ and
$\bench{GpuSpeedB}\times$ at $0.15\%$. At $d=5$, SOFT v3
returns \bench{GpuLargeA} and \bench{GpuLargeB} thousand records per
second. Every schedule we tested for this coherent circuit
exceeded the active width limit of 30 in Clifft's CUDA
implementation. No competing GPU rate was available, so we
report no speedup for these two rows.

For $d=5$ memory with coherent noise the corresponding rates
are \bench{GpuMemA} and \bench{GpuMemB} thousand records per second,
including conversion of 145 physical measurements into
120 detector bits and one logical bit. Under pure Pauli noise,
xtim is the fastest GPU reference on all eight inputs.
SOFT v3 achieves $\bench{GpuMinThree}$--$\bench{GpuMaxThree}$
times its throughput at $d=3$ and
$\bench{GpuMinFive}$--$\bench{GpuMaxFive}$ times at $d=5$.
We implemented batched output for Magna and checked the
records bit by bit against its original interface.

The active-statevector implementation of Tsim does not
support CUDA in the versions tested. We therefore also tried
the three stabilizer decomposition methods available in Tsim,
allowing 75 seconds and 16\,GiB of host memory for each
preliminary test, including compilation. For $d=3$ MSC under
pure Pauli noise, the \texttt{cutting} method with JAX on CUDA
produced verified records. We used the default 32-bit precision
of JAX and retained all terms in the
decomposition. We obtained no other verified GPU rates for
Tsim within these limits.

Figure~\ref{fig:hardware}(a) isolates the cost of returning
records. On each device, we used the same sampler and random
draws with and without output arrays. Both runs accumulated
identical counts. For pure Pauli noise the GPU led on counts
at both distances. Returning records reduced its rate from
\bench{GpuCountThree} to \bench{GpuRecordThree} billion attempts
per second at $d=3$ and from \bench{GpuCountFive} to
\bench{GpuRecordFive} billion at $d=5$. This cost includes
record preparation, synchronization and transfer to the host.
It reverses the CPU--GPU ranking at $d=3$. For $d=3$ MSC with
$ZZ$ rotations, the CPU-to-GPU ratio rises from
\bench{RatioCount} to \bench{RatioRecord}.

For $d=5$ MSC with $ZZ$ rotations, the GPU returns only
\bench{GpuPer}~MB/s of records. Each CUDA block works on a
single contraction, whereas each CPU core can contract a
different sample. Figure~\ref{fig:hardware}(b) uses the same
compiled plan and $2^{17}$ attempts per batch at every point.
CPU throughput increases from \bench{ScaleOne} records/s on
one core to \bench{ScaleSixteen}, \bench{ScaleThirtyTwo}
and \bench{ScaleWide} on 16, 32 and 64 cores, a
$\bench{ScaleFactor}\times$ gain overall. The CPU uses the
same stored states at all core counts. The GPU uses its
own selection. Across all five configurations the 108-bit
records agreed bit for bit for both streams. In a separate
control, swapping the two sets of stored states changed each
device's median rate by less than $1\%$.

\begin{table*}[t]
\caption{Effect of $ZZ$ noise on magic state cultivation.
Of the $A$ accepted states, $E$ fail the logical check.
The power of ten applies to the conditional LER
and its pointwise 95\% confidence interval.}
\label{tab:msc}
\toptab
\setlength{\tabcolsep}{3pt}
\begin{tabular*}{\textwidth}{@{\extracolsep{\fill}}rrrrrrrr@{}}
\toprule
$d$ & $p$ (\%) & $\theta$ (mrad) & Accepted $A$ & Errors $E$ & Discard (\%) &
Conditional LER $[95\%\ \mathrm{CI}]$ & $F_T$ (\%)\\
\midrule
3 & 0.10 & 0 & 11,798,811,247 & 10,671 & 31.322 & $9.04\ [8.87,\, 9.22]\times 10^{-7}$ & 99.9999096 \\
 &  & 10 & 10,377,450,695 & 168,085 & 39.595 & $1.62\ [1.61,\, 1.63]\times 10^{-5}$ & 99.99838 \\
 &  & 20 & 7,540,489,229 & 1,683,117 & 56.109 & $2.232\ [2.229,\, 2.235]\times 10^{-4}$ & 99.9777 \\
 & 0.15 & 0 & 9,782,549,286 & 25,085 & 43.058 & $2.56\ [2.53,\, 2.60]\times 10^{-6}$ & 99.999744 \\
 &  & 10 & 8,607,279,380 & 202,361 & 49.899 & $2.35\ [2.34,\, 2.36]\times 10^{-5}$ & 99.99765 \\
 &  & 20 & 6,258,601,474 & 1,593,095 & 63.570 & $2.545\ [2.541,\, 2.549]\times 10^{-4}$ & 99.9745 \\
\midrule
5 & 0.10 & 0 & 158,280,709,793 & 527 & 85.604 & $3.33\ [3.05,\, 3.63]\times 10^{-9}$ & 99.999999667 \\
 &  & 10 & 276,906,838 & 110 & 93.553 & $3.97\ [3.26,\, 4.79]\times 10^{-7}$ & 99.9999603 \\
 &  & 20 & 8,994,025 & 323 & 99.162 & $3.59\ [3.21,\, 4.01]\times 10^{-5}$ & 99.99641 \\
 & 0.15 & 0 & 30,082,297,891 & 503 & 94.528 & $1.67\ [1.53,\, 1.82]\times 10^{-8}$ & 99.99999833 \\
 &  & 10 & 52,851,232 & 27 & 97.539 & $5.11\ [3.37,\, 7.43]\times 10^{-7}$ & 99.9999489 \\
 &  & 20 & 3,469,714 & 130 & 99.677 & $3.75\ [3.13,\, 4.45]\times 10^{-5}$ & 99.99625 \\
 
\bottomrule
\end{tabular*}
\end{table*}

Figure~\ref{fig:cost} compares noise models using these same
full-record timings. At $d=3$ most samples still come from the
precomputed distribution after adding $ZZ$ rotations. At $d=5$
the rotations prevent the use of the quadratic form for MSC
or direct sampling of Pauli faults for memory. For example,
at $p=0.1\%$ they multiply the GPU time per $d=5$ memory
attempt by $\sci{\bench{GpuSlowdown}}{4}$.

\subsection{Effect of coherent \texorpdfstring{$ZZ$}{ZZ} noise}\label{sec:effect}

For MSC we discard an attempt if any detector fires. Of $N$
attempts, let $A$ pass postselection and $E$ of these fail the
ideal logical measurement. We estimate the discard rate $D$,
conditional LER $L$, and fidelity $F_T$ by
\begin{equation}
 \widehat D=1-\frac{A}{N},\qquad
 \widehat L=\frac{E}{A},\qquad
 \widehat F_T=1-\widehat L .
 \label{eq:metrics}
\end{equation}
Here $F_T=\bra{T}\rho\ket{T}$ for the accepted logical state
$\rho$. We estimate the mean number of attempts per accepted
state by $N/A$ and use two-sided 95\% Clopper--Pearson
intervals~\cite{clopper} for $D$ and $L$ with denominators
$N$ and $A$, respectively.

\begin{figure}[t]
\centering
\includegraphics[width=\columnwidth]{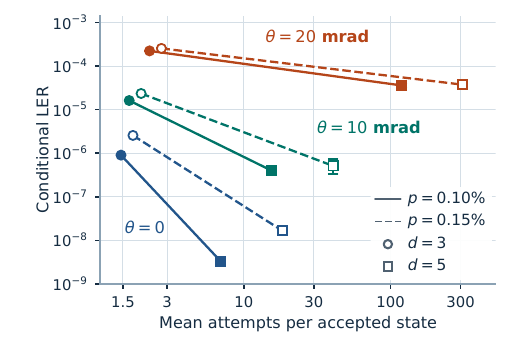}
\caption{Conditional LER versus mean attempts per accepted state.
Lines join $d=3$ and $5$ at fixed $p$ and $\theta$.
Bars show pointwise 95\% confidence intervals.}
\label{fig:yield}
\end{figure}

At $d=3$ and $p=0.1\%$, adding the $20$ mrad rotations reduces
acceptance from $68.68\%$ to $43.89\%$ (Table~\ref{tab:msc}).
The mean number of attempts per accepted state increases by
a factor of 1.56 and the conditional LER by a factor of 247.
At $p=0.15\%$, the discard rate rises from $43.06\%$ to
$63.57\%$ and the conditional LER increases by a factor of 99.3.

Under pure Pauli noise at $p=0.1\%$, increasing $d$ from 3
to 5 raises the mean number of attempts from 1.46 to 6.95
and reduces the conditional LER by a factor of 272
(Fig.~\ref{fig:yield}).
At $p=0.15\%$, the $d=5$ circuit requires 18.3 attempts per
accepted state and achieves a conditional LER of $\sci{1.67}{-8}$.

At $p=0.15\%$ and 10 mrad, the estimated conditional LER
falls by a factor of 46.0 from $d=3$ to $5$, while the mean
number of attempts per accepted state rises from 2.00 to 40.6.

For $d=5$ MSC at $p=0.1\%$, adding $ZZ$ rotations with
$\theta=0.02$ rad raises the discard rate from $85.60\%$ to
$99.16\%$ and the conditional LER from $\sci{3.33}{-9}$ to
$\sci{3.59}{-5}$, a factor of $\sci{1.08}{4}$.

At this angle, increasing $d$ from 3 to 5 reduces the conditional
LER by a factor of 6.22 and raises the mean number of attempts
from 2.28 to 119, a factor of 52.4. At $p=0.15\%$ the factors
are 6.79 and 113, respectively. At $d=5$ we cannot resolve a
difference in conditional LER between the two values of $p$.

For $d=5$ MSC at $p=0.1\%$, doubling $\theta$ from 0.01
to 0.02 rad increases the probability $E/N$ of accepting an
erroneous state per attempt by a factor of 11.7 and raises
the mean number of attempts per accepted state from 15.5 to 119.
Together these changes increase the conditional LER,
$E/A=(E/N)(N/A)$, by a factor of 90.4.

\begin{table}[t]
\caption{Surface-code memory after $d$ rounds without postselection.
$P_{\rm det}$ is the probability that at least one detector fires.
$E$ counts logical errors after decoding.}
\label{tab:memory}
\toptab
\setlength{\tabcolsep}{2pt}
\begin{tabular*}{\columnwidth}{@{\extracolsep{\fill}}rrrrrrr@{}}
\toprule
$d$ & $p$ (\%) & $\theta$ (mrad) & $P_{\rm det}$ (\%) & $E$ & LER (\%) & $F_X$ (\%) \\
\midrule
3 & 0.10 & 0 & 25.76 & 23,512 & 0.140 & 99.860 \\
 &  & 20 & 46.17 & 615,075 & 3.67 & 96.33 \\
 & 0.15 & 0 & 36.03 & 51,706 & 0.308 & 99.692 \\
 &  & 20 & 53.62 & 690,647 & 4.12 & 95.88 \\
\midrule
5 & 0.10 & 0 & 75.30 & 3,557 & 0.0212 & 99.9788 \\
 &  & 20 & 96.13 & 505,118 & 6.02 & 93.98 \\
 & 0.15 & 0 & 87.71 & 12,021 & 0.0717 & 99.9283 \\
 &  & 20 & 98.07 & 567,270 & 6.76 & 93.24 \\
 
\bottomrule
\end{tabular*}
\end{table}

For surface-code memory the discard rate is zero. We decode
every sample using minimum-weight perfect matching in
PyMatching 2.4.0~\cite{matching}. At each $p$ we use the
matching graph derived from the Pauli circuit for both values
of $\theta$. A logical error occurs if the predicted observable
differs from the measured one. We report the probability $F_X$
of recovering the initial logical $X$ eigenvalue, which tests
the memory in a single basis.

As shown in Table~\ref{tab:memory}, a nonzero syndrome need
not imply a logical error. At $p=0.1\%$ under pure Pauli
noise, at least one detector fires in $75.30\%$ of the $d=5$ samples.
After decoding, only $0.0212\%$ have a logical error, compared
with $0.140\%$ at $d=3$. Increasing the distance thus reduces
the logical error rate by a factor of 6.61. At $p=0.15\%$
the reduction factor is 4.30.

With the additional $ZZ$ rotations, the logical error rates
at $d=3$ and $d=5$ are $3.67\%$ and $6.02\%$ for $p=0.1\%$,
and $4.12\%$ and $6.76\%$ for $p=0.15\%$, respectively.
The $d=5$ memory has 1.64 times the logical error rate of
the $d=3$ memory in both cases. Increasing $d$ also increases
the number of rounds and the number of couplings on which
phase errors can accumulate. Moreover, the matching graph
accounts only for stochastic noise. The observed ordering is
specific to these circuits and this decoder.

We independently checked the 16 benchmark inputs at $\theta=0$
and $0.02$ rad using Stim 1.16.0 for memory under pure Pauli
noise and Clifft 0.15.0 otherwise.
For each input we compared the probability of a nonzero
syndrome and the logical error rate. For MSC we conditioned
the latter on acceptance. We used a two-sided Fisher exact
test for at most 50,000 events in the two samples combined
and a two-sample score test otherwise.

\begin{table}[t]
\caption{Independent checks for $d=5$ MSC at $p=0.1\%$.
The discard rate $D$ is for pure Pauli noise, and the conditional
LER $L$ is for $\theta=20$ mrad.
Parentheses give logical error counts. $P$ is the
unadjusted two-sided $p$-value.}
\label{tab:confirmation}
\toptab
\setlength{\tabcolsep}{2pt}
\begin{tabular*}{\columnwidth}{@{\extracolsep{\fill}}llrlrr@{}}
\toprule
Metric & Run & SOFT v3 & Reference & Estimate & $P$ \\
\midrule
$D$ (\%) & Main & 85.60445 & Clifft & 85.60407 & 0.0447 \\
 & Repeat & 85.60437 & Clifft & 85.60465 & 0.0683 \\
 & Main & 85.60445 & xtim CPU & 85.59945 & 0.559 \\
 & Main & 85.60445 & xtim GPU & 85.59605 & 0.327 \\
\midrule
$10^5 L$ & Main & 3.59 (323) & Clifft & 5.70 (32) & 0.0172 \\
 & Repeat & 3.36 (302) & Clifft & 3.78 (85) & 0.341 \\
 
\bottomrule
\end{tabular*}
\end{table}

None of the 32 comparisons with Stim and Clifft was significant at the 5\% level
after Bonferroni correction. We repeated the two comparisons
with unadjusted $P<0.05$ using independent random numbers
(Table~\ref{tab:confirmation}). The SOFT v3 and Clifft estimates
of $D$ reversed order, and neither comparison was significant
in the second run.
The precision of the comparison of $L$ is still limited by
the 85 logical errors observed by Clifft. For these two
comparisons, Table~\ref{tab:msc} uses only the first run.

We also checked both versions of xtim on all eight Pauli
inputs using independent samples. All 32 unadjusted $p$-values
for these comparisons with SOFT v3 exceeded 0.08. Neither version
produced an accepted logical error at $d=5$ MSC, so these
samples have little power to test its conditional LER.

Finally, we used independent samples to compare each output
bit and the parity of each pair of bits before postselection
or decoding. None of the 1,100 single-bit or 54,192 pairwise
comparisons was significant after Bonferroni correction over
these 55,292 Fisher exact tests. These checks do not determine
higher-order correlations.

\section{Conclusion and Discussion}\label{sec:discussion}

In this work, we have presented SOFT v3 for the simulation of
fault-tolerant quantum circuits under coherent and stochastic
noise. By combining the generalized stabilizer tableau with
tensor network contraction, we have simulated the $d=5$ MSC
circuit with 2,150 additional $ZZ$ rotations. At $p=0.1\%$,
increasing the cultivation distance from three to five reduces
the conditional LER by a factor of 272 under pure Pauli noise.
With $20$ mrad $ZZ$ rotations, the same change in
distance reduces the conditional LER by a factor of 6.22 and
increases the mean number of attempts per accepted state by
a factor of 52.4.

The cost of extending these calculations depends on the
contraction order and the compiled circuit. A direct contraction
processes $O(\sum_j 2^{w_j})$ entries. A single dense vector of
double-precision complex amplitudes occupies $16\cdot 2^{w_{\max}}$
bytes. At $20$ mrad the width rises from 8 to 15 for MSC and
from 6 to 16 for memory as $d$ increases from 3 to 5
(Table~\ref{tab:reduction}). The two $d=5$ vectors require
512~KiB and 1~MiB, respectively. Each extra active index
doubles this storage. At width 31 one vector alone would take
32~GiB, leaving no room on our GPU for concurrent samples,
workspace or cached states. This is a storage estimate. The two
distances do not establish a scaling law in $d$.

For $d=7$ or MSC with the escape stage, one must first test the
compiled axes and measure the widths in Eq.~\eqref{eq:width}.
Neither circuit was benchmarked here. Adding gate teleportation
can also introduce adaptive rotations that fail the commutation
test. For wider commuting programs, one could contract repeated
syndrome-extraction blocks once and distribute the sum over the
remaining boundary indices among several GPUs.

Another interesting direction is to combine the simulator with
a streaming decoder~\cite{skoric,practical}. The simulator could
supply one syndrome round at a time and keep track of the
Pauli frame until a gate requires a decoding decision. Commuting
a frame update through a subsequent $ZZ$ rotation may reverse
the sign of the angle. If the decision is late, the simulator
could insert additional rounds of syndrome extraction, including
the noise accumulated during these rounds. This would allow us
to estimate how decoder latency affects both the execution time
and the logical error rate of a fault-tolerant computation.

\section*{Acknowledgement}
The authors acknowledge the assistance of GPT-6.3 Astra in preparing this manuscript.
\clearpage
\balance
\bibliographystyle{IEEEtran}
\bibliography{references}

@inproceedings{gottesman,
  author = {Daniel Gottesman},
  title = {The {Heisenberg} representation of quantum computers},
  booktitle = {Proc. XXII Int. Colloq. Group Theoretical Methods in Physics},
  pages = {32--43}, year = {1999},
  note = {\href{https://arxiv.org/abs/quant-ph/9807006}{arXiv:quant-ph/9807006}}
}

@article{aaronson,
  author = {Scott Aaronson and Daniel Gottesman},
  title = {Improved simulation of stabilizer circuits},
  journal = {Phys. Rev. A}, volume = {70}, pages = {052328}, year = {2004},
  doi = {10.1103/PhysRevA.70.052328}
}

@article{stim,
  author = {Craig Gidney},
  title = {{Stim}: A fast stabilizer circuit simulator},
  journal = {Quantum}, volume = {5}, pages = {497}, year = {2021},
  doi = {10.22331/q-2021-07-06-497}
}

@article{bravyikitaev,
  author = {Sergey Bravyi and Alexei Kitaev},
  title = {Universal quantum computation with ideal {Clifford} gates and noisy ancillas},
  journal = {Phys. Rev. A}, volume = {71}, pages = {022316}, year = {2005},
  doi = {10.1103/PhysRevA.71.022316}
}

@article{bravyigosset,
  author = {Sergey Bravyi and David Gosset},
  title = {Improved classical simulation of quantum circuits dominated by {Clifford} gates},
  journal = {Phys. Rev. Lett.}, volume = {116}, pages = {250501}, year = {2016},
  doi = {10.1103/PhysRevLett.116.250501}
}

@misc{cultivation,
  author = {Craig Gidney and Noah Shutty and Cody Jones},
  title = {Magic state cultivation: Growing {$T$} states as cheap as {CNOT} gates},
  year = {2024}, howpublished = {\href{https://arxiv.org/abs/2409.17595}{arXiv:2409.17595}}
}

@misc{wanexact,
  author = {Kwok Ho Wan and Ainhoa Zapirain},
  title = {Exact logical error rates for magic state cultivation},
  year = {2026}, howpublished = {\href{https://arxiv.org/abs/2609.18922}{arXiv:2609.18922}}
}

@article{bravyi,
  author = {Sergey Bravyi and Matthias Englbrecht and Robert K{\"o}nig and Nolan Peard},
  title = {Correcting coherent errors with surface codes},
  journal = {npj Quantum Inf.}, volume = {4}, pages = {55}, year = {2018},
  doi = {10.1038/s41534-018-0106-y}
}

@article{beale,
  author = {Stefanie J. Beale and Joel J. Wallman and Mauricio Guti{\'e}rrez and Kenneth R. Brown and Raymond Laflamme},
  title = {Quantum error correction decoheres noise},
  journal = {Phys. Rev. Lett.}, volume = {121}, pages = {190501}, year = {2018},
  doi = {10.1103/PhysRevLett.121.190501}
}

@article{iverson,
  author = {Joseph K. Iverson and John Preskill},
  title = {Coherence in logical quantum channels},
  journal = {New J. Phys.}, volume = {22}, pages = {073066}, year = {2020},
  doi = {10.1088/1367-2630/ab8e5c}
}

@misc{harper,
  author = {Ben Harper and Azar C. Nakhl and Martin Sevior and Muhammad Usman},
  title = {Non-{Clifford} crosstalk noise in surface codes using hybrid stabilizer-tensor network methods},
  year = {2026}, howpublished = {\href{https://arxiv.org/abs/2605.29514}{arXiv:2605.29514}}
}

@misc{camps,
  author = {Jiale Huang and Yaojian Chen and Ke Liu and Dingshun Lv and Mingpu Qin},
  title = {Accelerating quantum error correction simulations under coherent noise with compiled {Clifford}-augmented matrix product states},
  year = {2026}, howpublished = {\href{https://arxiv.org/abs/2611.24044v1}{arXiv:2611.24044v1}}
}

@misc{soft,
  author = {Riling Li and Keli Zheng and Yiming Zhang and Huazhe Lou and Shenggang Ying and Ke Liu and Xiaoming Sun},
  title = {{SOFT}: A high-performance simulator for universal fault-tolerant quantum circuits},
  year = {2025}, howpublished = {\href{https://arxiv.org/abs/2512.23037}{arXiv:2512.23037}}
}

@misc{symft,
  author = {Wang Fang and Huazhe Lou and Riling Li},
  title = {{SymFT}: Universal fault-tolerant quantum circuit simulation via symbolic {Clifford}--{Pauli} frames and stabilizer coordinates},
  year = {2026}, howpublished = {\href{https://arxiv.org/abs/2607.28600}{arXiv:2607.28600}}
}

@article{generalized,
  author = {{\'E}loi Descamps and Borivoje Daki{\'c}},
  title = {On the stabilizer formalism and its generalization},
  journal = {J. Phys. A: Math. Theor.}, volume = {57}, pages = {455301}, year = {2024},
  doi = {10.1088/1751-8121/ad8607}
}

@misc{tsim,
  author = {Rafael Haenel and Xiuzhe Luo and Chen Zhao},
  title = {{Tsim}: Fast universal simulator for quantum error correction},
  year = {2026}, howpublished = {\href{https://arxiv.org/abs/2604.01059}{arXiv:2604.01059}}
}

@misc{tsimactive,
  author = {{QuEra Computing}},
  title = {{Tsim}: Faster near-{Clifford} simulation with active statevectors and a new {ZX} engine},
  howpublished = {\href{https://bloqade.quera.com/blog/introducing-tsim-1-0-0/}{Bloqade Blog}},
  month = nov, year = {2026}
}

@article{markov,
  author = {Igor L. Markov and Yaoyun Shi},
  title = {Simulating quantum computation by contracting tensor networks},
  journal = {SIAM J. Comput.}, volume = {38}, pages = {963--981}, year = {2008},
  doi = {10.1137/050644756}
}

@article{trellis,
  author = {F. R. Kschischang and V. Sorokine},
  title = {On the trellis structure of block codes},
  journal = {IEEE Trans. Inf. Theory}, volume = {41}, number = {6},
  pages = {1924--1937}, year = {1995}, doi = {10.1109/18.476317}
}

@inproceedings{philox,
  author = {John K. Salmon and Mark A. Moraes and Ron O. Dror and David E. Shaw},
  title = {Parallel random numbers: As easy as 1, 2, 3},
  booktitle = {Proc. Int. Conf. High Performance Computing, Networking, Storage and Analysis (SC)},
  pages = {1--12}, year = {2011}, doi = {10.1145/2063384.2063405}
}

@article{matching,
  author = {Oscar Higgott and Craig Gidney},
  title = {Sparse {Blossom}: Correcting a million errors per core second with minimum-weight matching},
  journal = {Quantum}, volume = {9}, pages = {1600}, year = {2025},
  doi = {10.22331/q-2025-01-20-1600}
}

@article{clopper,
  author = {C. J. Clopper and E. S. Pearson},
  title = {The use of confidence or fiducial limits illustrated in the case of the binomial},
  journal = {Biometrika}, volume = {26}, number = {4}, pages = {404--413}, year = {1934},
  doi = {10.1093/biomet/26.4.404}
}

@misc{clifft,
  author = {Bradley A. Chase and Farrokh Labib},
  title = {{Clifft}: Fast exact simulation of near-{Clifford} quantum circuits},
  year = {2026}, howpublished = {\href{https://arxiv.org/abs/2604.27058}{arXiv:2604.27058}}
}

@misc{magna,
  author = {Yifei Wang and Yingfei Gu},
  title = {{Magna}: Simulating magic state factories as cheaply as {Clifford} circuits},
  year = {2026}, howpublished = {\href{https://arxiv.org/abs/2610.22315}{arXiv:2610.22315}}
}

@misc{xtim,
  author = {Isaac H. Kim},
  title = {Extended detector error model},
  year = {2026}, howpublished = {\href{https://arxiv.org/abs/2612.09313}{arXiv:2612.09313}}
}

@article{stn,
  author = {Sergi Masot-Llima and Artur Garcia-Saez},
  title = {Stabilizer tensor networks: Universal quantum simulator on a basis of stabilizer states},
  journal = {Phys. Rev. Lett.}, volume = {133}, pages = {230601}, year = {2024},
  doi = {10.1103/PhysRevLett.133.230601}
}

@article{krinner,
  author = {S. Krinner and S. Lazar and A. Remm and C. K. Andersen and N. Lacroix and G. J. Norris and C. Hellings and M. Gabureac and C. Eichler and A. Wallraff},
  title = {Benchmarking coherent errors in controlled-phase gates due to spectator qubits},
  journal = {Phys. Rev. Applied}, volume = {14}, pages = {024042}, year = {2020},
  doi = {10.1103/PhysRevApplied.14.024042}
}

@article{kandala,
  author = {A. Kandala and K. X. Wei and S. Srinivasan and E. Magesan and S. Carnevale and G. A. Keefe and D. Klaus and O. Dial and D. C. McKay},
  title = {Demonstration of a high-fidelity {CNOT} gate for fixed-frequency transmons with engineered {$ZZ$} suppression},
  journal = {Phys. Rev. Lett.}, volume = {127}, pages = {130501}, year = {2021},
  doi = {10.1103/PhysRevLett.127.130501}
}

@article{skoric,
  author = {Luka Skoric and Dan E. Browne and Kenton M. Barnes and Neil I. Gillespie and Earl T. Campbell},
  title = {Parallel window decoding enables scalable fault tolerant quantum computation},
  journal = {Nat. Commun.}, volume = {14}, pages = {7040}, year = {2023},
  doi = {10.1038/s41467-023-42482-1}
}

@misc{practical,
  author = {Riling Li},
  title = {Practical streaming decoding of surface codes on a single {CPU}},
  year = {2026}, howpublished = {\href{https://arxiv.org/abs/2612.16049}{arXiv:2612.16049}}
}

@article{dehaene,
  author = {Jeroen Dehaene and Bart {De Moor}},
  title = {Clifford group, stabilizer states, and linear and quadratic operations over {GF}(2)},
  journal = {Phys. Rev. A}, volume = {68}, pages = {042318}, year = {2003},
  doi = {10.1103/PhysRevA.68.042318}
}
\end{document}